\documentclass{aa}  
\usepackage{xcolor}
\usepackage[table]{xcolor}
\usepackage{tabularx}
\usepackage{array} 
\usepackage{arydshln}

\begin{document} 

\newcommand{\solarM}{\,\mathrm{M}_\odot}
\newcommand{\solarL}{\,\mathrm{L}_\odot}
\newcommand{\E}[1]{\times10^{#1}}
\newcommand{\nH}{\,\mathrm{cm}^{-2}}
\newcommand{\ergcms}{\,\mathrm{erg}\,\mathrm{cm}^{-2}\,\mathrm{s}^{-1}}
\newcommand{\asec}{\,\mathrm{arcsec}}
\newcommand{\amin}{\,\mathrm{arcmin}}
\newcommand{\magnitude}{\,\mathrm{mag}}
\newcommand{\ergs}{\,\mathrm{erg}\,\mathrm{s}^{-1}}
\newcommand{\pdotunit}{\,\mathrm{s}\,\mathrm{s}^{-1}}
\newcommand{\LX}{L_\mathrm{X}}
\newcommand{\LEdd}{L_\mathrm{Edd}}
\newcommand{\pspin}{P_\mathrm{spin}}
\newcommand{\porb}{P_\mathrm{orb}}
\newcommand{\asini}{a_\mathrm{x}\sin i}
\newcommand{\FX}{F_\mathrm{X}}
\newcommand{\apm}[2]{_{-#1}^{+#2}}
\newcommand{\xmm}{\emph{XMM-Newton}}
\newcommand{\swift}{\emph{Swift}}
\newcommand{\chandra}{\emph{Chandra}}
\newcommand{\erosita}{\emph{eROSITA}}
\newcommand{\nustar}{\emph{NuSTAR}}

   \title{ MeerKAT's discovery of a radio emitting bubble around the pulsating ULX NGC 1313 X-2}
   \titlerunning{Radio bubble around NGC 1313 X-2}
   \authorrunning{C. Salvaggio et al.}
   %\subtitle{I. Overviewing the $\kappa$-mechanism}

     \author{C. Salvaggio\inst{1}\thanks{E-mail:chiara.salvaggio@inaf.it }
    \and S. E. Motta\inst{1}
    \and I. Mariani \inst{1,2}
    \and R. Soria \inst{3,4,5}
    \and P. Atri\inst{6,7}
    \and R. P. Fender \inst{8}
     \and A. Belfiore\inst{9}
     \and A. Wolter\inst{1}
    \and C. Pinto\inst{10}
   \and R. Amato\inst{9}
   \and E. Ambrosi\inst{10}
   \and   S. Caserta\inst{11,10}
    \and M. Imbrogno\inst{12,13,9}
}

   \institute{INAF -- Osservatorio Astronomico di Brera, via E. Bianchi 46, I-23807 Merate (LC), Italy %1
% \email{chiara.salvaggio@inaf.it}
         \and %2
        Università degli Studi di Milano Bicocca, Dipartimento di Fisica, Piazza dell'Ateneo Nuovo, 1 - 20126, Milano Casella, Italy
          \and
      INAF -- Osservatorio Astrofisico di Torino, Strada Osservatorio 20, I-10025 Pino Torinese, Italy
      \and
      College of Astronomy and Space Sciences, University of the Chinese Academy of Sciences, Beijing 100049, People’s Republic of China
      \and
      Sydney Institute for Astronomy, School of Physics A28, The, University of Sydney, Sydney, NSW, Australia
      \and 
      ASTRON, Netherlands Institute for Radio Astronomy, Oude Hoogeveensedijk 4, 7991 PD Dwingeloo, The Netherlands
      \and
     Department of Astrophysics/IMAPP, Radboud University, P.O. Box 9010, 6500 GL, Nijmegen, The Netherlands
     \and
     Astrophysics, Department of Physics, University of Oxford, Keble Road, Oxford, OX1 3RH, UK
     \and 
     INAF -- Osservatorio Astronomico di Roma, via Frascati 33, I-00078 Monte Porzio Catone (RM), Italy 
     \and
       INAF – IASF Palermo, Via U. La Malfa 153, I-90146 Palermo, Italy \and 
       Università degli Studi di Palermo, Dipartimento di Fisica e Chimica, Via Archirafi 36, I-90123 Palermo, Italy
       \and 
       Institute of Space Sciences (ICE, CSIC), Campus UAB, Carrer de Can Magrans s/n, E-08193 Barcelona, Spain
       \and
       Institut d’Estudis Espacials de Catalunya (IEEC), E-08860 Castelldefels (Barcelona), Spain}

   \date{Received MONTH XX, YYYY; accepted MONTH XX, YYYY}

% \abstract{}{}{}{}{} 
% 5 {} token are mandatory
 
  \abstract
   { Huge extended structures, emitting in optical, radio, or X-rays, are observed around some ultraluminous X-ray sources (ULXs). Most of them are consistent with shock-ionised bubbles, originating from the interaction of powerful outflows with the surrounding environment.
   }
   {  Here, we present the first detection of a radio bubble around the pulsating ULX NGC 1313 X-2. 
   }
   { We detected the bubble thanks to the analysis of an archival MeerKAT dataset. We characterised the bubble morphology and applied two different methods (the standard bubble theory and a self-similar jet model) to estimate the feedback of the ULX on its environment and the bubble age. 
   
   }
   { The bubble emission is most-likely dominated by thin synchrotron  emission. A bright hotspot region is visible in the bubble, which we suggest to originate from the site where the outflows impact the interstellar medium (ISM), causing enhanced radio emission. The mechanical power, needed to form the observed extended structure, is of the order of 10$^{37-38}$ erg s$^{-1}$ or 10$^{39}$ erg s$^{-1}$, depending on the outflow nature, respectively, a collimated jet or a larger opening angle wind. We estimated the bubble age to be of a few Myr, consistent with the ages found in other ULX bubbles. 
   
  }
   % conclusions heading (mandatory)
  {
  The bubble around NGC 1313 X-2 contains a large amount of energy, comparable with the energy in the Galactic structures around accreting black holes. Bubbles are important to understand ULX feedback on the surrounding ISM, especially considered that many are powered by neutron stars. Only a small sample of bubbles have been studied in the radio, thus, given also the strong dependence on models and assumptions when quantifying the ULX output, it is important to extend such studies to more sources. 

   }
   \keywords{ galaxies: individual: NGC 1313 -- Accretion, accretion disks -- ISM: bubbles -- ISM: jets and outflows -- X-rays: binaries
               }

   \maketitle
%
%-------------------------------------------------------------------

\section{Introduction}
Ultraluminous X-ray sources (ULXs) are a class of extreme extragalactic X-ray binaries, most of them powered through super-Eddington accretion (e.g. \citealt{Kaaret2017,King2023}). After their discovery in the 80s, they have been initially suggested to host intermediate mass black holes (IMBHs) undergoing sub-Eddington accretion (e.g. \citealt{Colbert1999}). The different spectral shape with respect to the Galactic X-ray binaries (e.g. \citealt{Roberts2007,Gladstone2009b}), the evidence of fast outflows predicted by super-Eddington accretion models (e.g. \citealt{Shakura1973,pinto2016}) and the detection of X-ray pulsations confirming the presence of a neutron star (NS) in some ULXs (e.g. \citealt{Bachetti2014}), have led to the conclusion that most ULXs might be stellar mass compact objects in super-Eddington accretion.  
From magneto-hydrodynamical simulations, we know that these winds most likely have a funnel shape, whose opening angle depends on the mass accretion rate, and a clumpy structure (e.g. \citealt{Kobayashi2018,Ohsuga2011,Kawashima2012}). High resolution X-ray spectroscopy revealed emission and blueshifted absorption lines, the latter implying wind velocities in the range 0.1-0.3c (e.g. \citealt{pinto2016,Kosec2021,pinto2023}).

Around a few of the closer ULXs, diffuse emission extended for hundreds of parsecs has been observed. This emission is consistent with a nebula or bubble around the ULX and it is usually observed in the optical, radio or X-ray band (e.g. \citealt{Pakull2002,Pakull2003,cseh2012,belfiore2019}). 
ULX bubbles are thought to be shock-ionised structures (e.g. \citealt{Pakull2003,Soria2021}), powered by the interaction of the ULX outflows (in the form of winds or jets) with the surrounding interstellar medium (ISM). Alternatively, if photoionisation can explain the extended emission around ULXs, we describe this as nebular emission (e.g. \citealt{Berghea2010}). 

Here, we report on the discovery of the first radio bubble around a pulsating ULX, X-2 \citep{Sathyaprakash2019} in the spiral galaxy NGC 1313 (distance of 4.25 Mpc, from \citealt{Tully2013}, which gives a scale of $\sim$20 pc/arcsec), which has a pulse period of $\sim$1.5 s, with MeerKAT data. 
The bubble was originally discovered from narrow-band optical imaging (\citealt{Pakull2002,Pakull2003,Zampieri2004,Ramsey2006,Zhou2022,Gurpide2024}). It has an optical size of $\sim$ 26" $\times$ 18" \citep{Zhou2022}, based on the extent of the H$_\alpha$ emission. A radio counterpart was so far unsuccessfully searched with the Australia Telescope Compact Array (ATCA), down to a detection limit of $\approx$0.1 mJy. We now report its detection, thanks to the higher brightness sensitivity of MeerKAT.  

The paper is organized as follows: in Section \ref{sec:ObsDataReduction} we describe the analysed observation and the data reduction. In Section \ref{sec:results} we present our analysis and results. Section \ref{sec:modelling} is dedicated to the application of physical models to derive the energy injected into the environment surrounding the ULX. In Section \ref{sec:Discussion} we discuss our results, while in Section \ref{sec:Conclusioni} we present our concluding considerations.

%--------------------------------------------------------------------
\section{Observations and data reduction}\label{sec:ObsDataReduction}
This work is based on the archival MeerKAT observation 1688685979, taken on July 6-7, 2023 in the L-band\footnote{the observation is publicly available in the SARAO MeerKAT archive https://archive.sarao.ac.za}. The central frequency is 1.2839 GHz and the bandwidth is 0.856 GHz. The field was observed in 10 scans of 30 minutes each, for a total on-target exposure time of $\sim$5 hours. The primary calibrator (flux and bandpass) is J0408-6545; the secondary calibrator (phase) is J0303-6211.
We analysed the observation with the python-based pipeline \textsc{OxKAT}\footnote{https://github.com/IanHeywood/oxkat/}  \citep{heywood2020}, which enables the semi-automatic processing of MeerKAT data. The measurement set was averaged down to 1024 channels. Data for both target and calibrators were flagged with the software \textsc{casa} \citep{CASAteam2022}. Three rounds of flagging were done: the first one is needed to remove the edges of the frequency bandpass, known bad channels and visibilities with zero amplitude. 
The second is meant to target Radio Frequency Interference (RFI) in time and frequency domains of the calibrators; this step was done before the derivation of the flux and the bandpass calibration from the primary and prior to the delay and the complex gain calibrations from the secondary calibrator. The described corrections were applied to the observed field, then data were averaged in time and frequency (8s, 8 channels) and split to obtain an average set which includes only the target. Another round of flagging was applied to the data, using the package \textsc{tricolour}\footnote{https://github.com/ratt-ru/tricolour} designed for RFI mitigation of MeerKAT data. A first image of the MeerKAT field (of $\sim$ 1$^\circ$.5) was obtained with WSClean \citep{Offringa2012}. We generated a first deconvolution map from this image. We self-calibrated the data with \textsc{cubical} \citep{Kenyon2018}, a tool that applies delays and phase corrections. Finally, we used the deconvolution map for a second round of imaging. 
For the spectral analysis, we performed the last step of imaging also averaging the frequency band in 4 channels, to maximize sensitivity and signal
to noise ratio in each bin. The central frequencies of the 4 channels are reported in table \ref{table:freq}. 

\begin{table}
 \caption{In this table we report the central frequency, band width, synthetized beam size and flux densities for the whole bubble, in the total and in each sub-band.}             % title of Table
 \label{table:freq}      % is used to refer this table in the text
 \centering                          % used for centering table
 \begin{tabular}{c c c c c}        % centred columns (4 columns)
 \hline\hline                 % inserts double horizontal lines
chan  & $\nu$ & width & beam size & flux dens\\    % table heading
        & GHz & GHz & FWHM ($\arcsec$) &  $\mu$Jy/beam\\
 \hline                        % inserts single horizontal line
    tot & 1.2839 & 0.856 & 6.82 &  41$\pm$7 \\ 
    0 & 0.9629 & 0.214 & 9.29 &  86$\pm$19\\      % inserting body of the table
    1 & 1.1769 &  0.214  & 7.72 &  84$\pm$13\\
    2 & 1.3909 &  0.214   & 6.59 &  66$\pm$8\\
    3 & 1.6049 &  0.214  & 5.56 &  62$\pm$9\\

 \hline                                   %inserts single line
\end{tabular}
 \end{table}

%--------------------------------------------------------------------

\begin{figure*}
    \centering
    \includegraphics[width=0.9\linewidth]{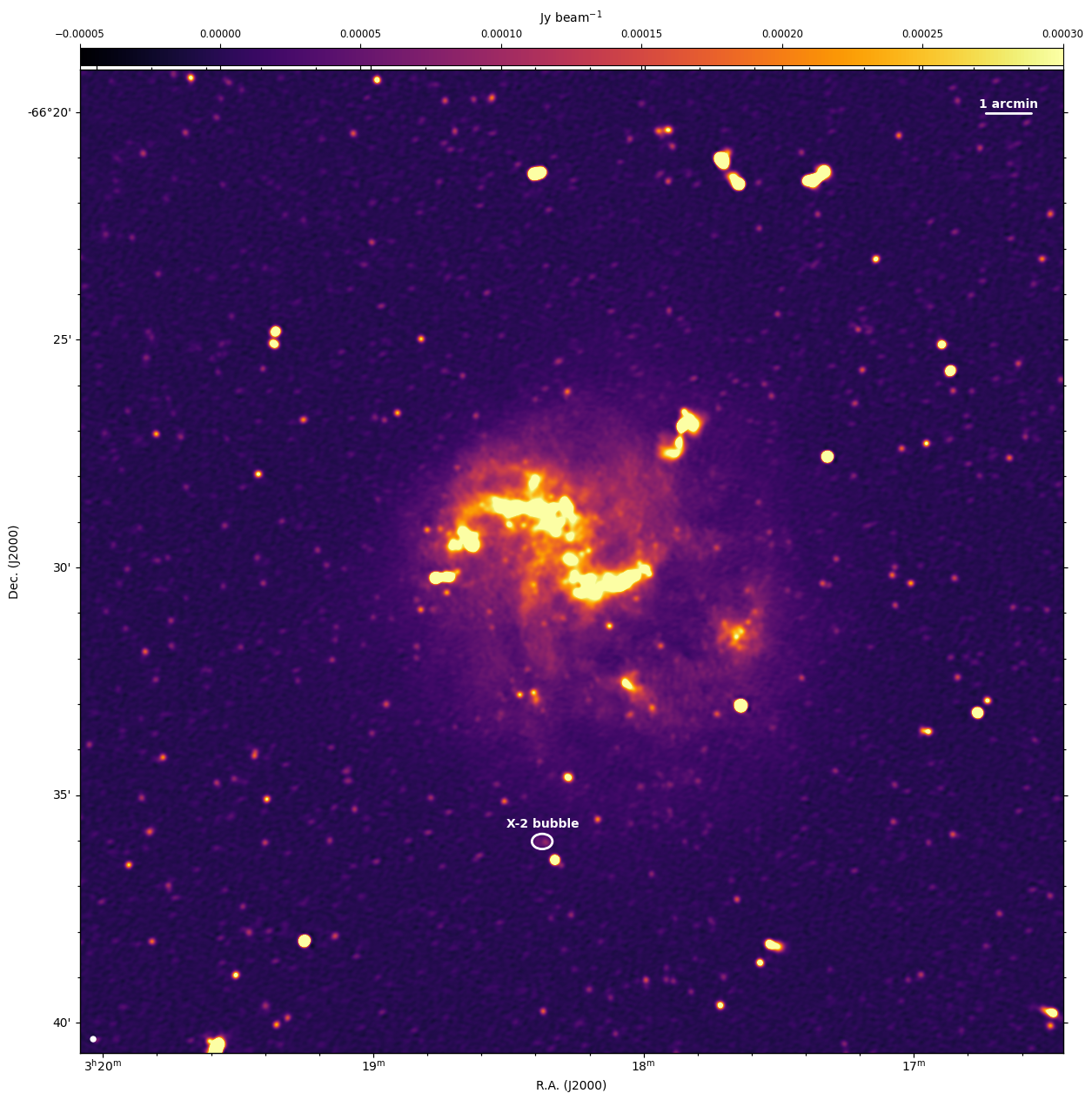}

    \caption{MeerKAT 1.28 GHz image of the galaxy NGC 1313 ($\sim$20\arcmin$\times$ 20\arcmin). The white ellipse indicates the extent of the radio bubble around X-2. The circular beam dimension is visible in the bottom-left corner of the image. }

    \label{fig:MeerKATfield}
\end{figure*}

\section{Imaging: data analysis and results}\label{sec:results}

\begin{figure}
    \centering
    \includegraphics[width=1\linewidth]{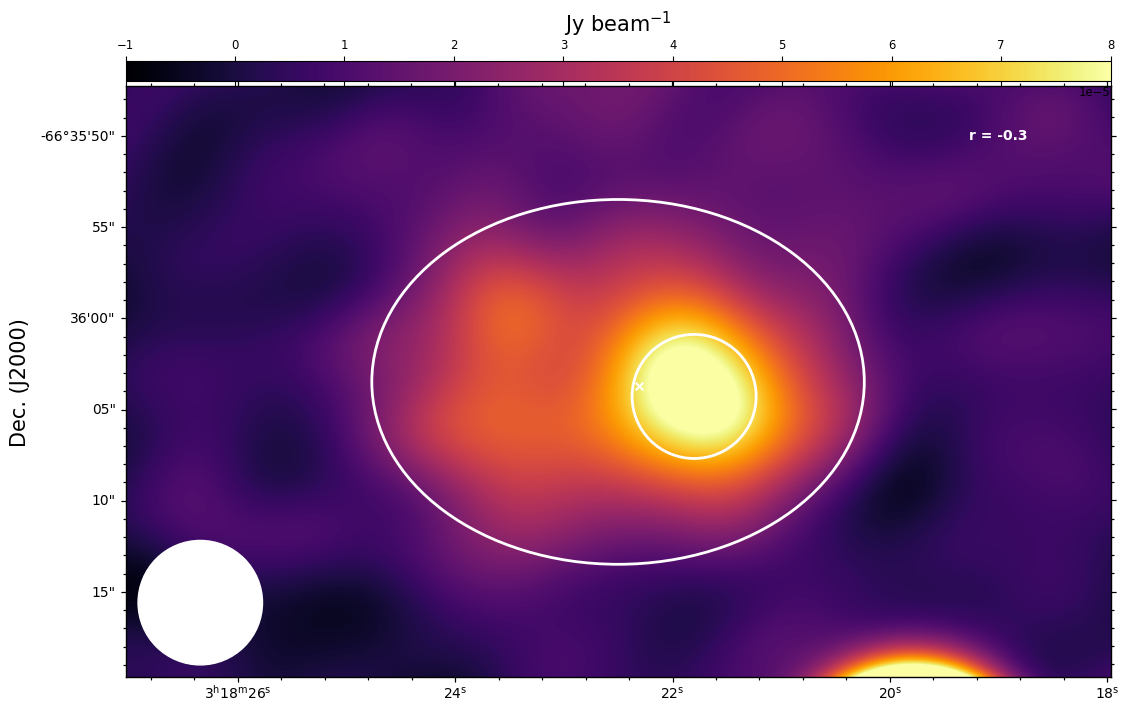}
    \includegraphics[width=1\linewidth]{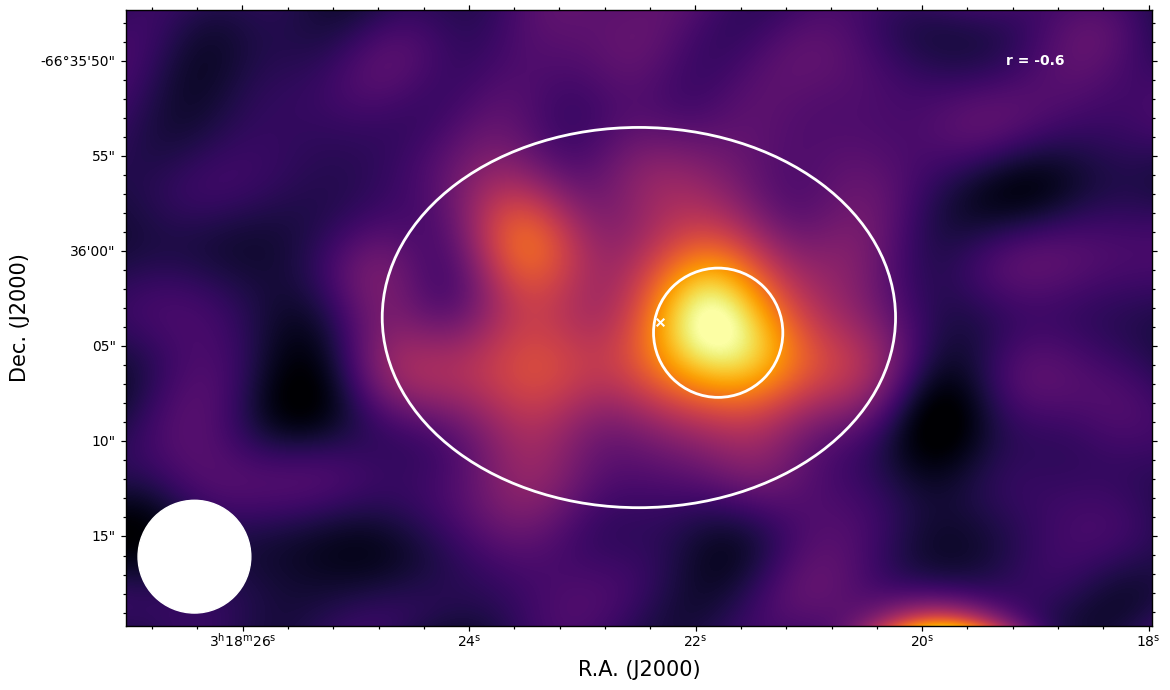}
    \caption{MeerKAT L-band image of the radio bubble around the ULX NGC 1313 X-2, obtained with Briggs parameter --0.3 (top panel) and --0.6 (lower panel). The white ellipse is the region used to study the whole bubble; the white circle is the region used to study the hotspot emission; the white cross indicates the ULX Chandra X-ray position. The full white circle on the left corner represent the beam dimension in each image. }
    \label{fig:MeerKATBubble}
\end{figure}

We imaged NGC 1313 and the surrounding field (Figure \ref{fig:MeerKATfield}). We looked for radio emission at or around the \chandra\ X-ray position of X-2, which is RA(J2000) = 03$^{h}$ 18$^{m}$ 22$^{s}$.31, Dec(J2000) = --66$^{\circ}$ 36\arcmin\  03\arcsec.73; \citep{Evans2024}.
Extended radio emission is clearly visible (see figure \ref{fig:MeerKATBubble}) at the target position. We observed a hotspot, consistent with the beam dimension, in the western part of the bubble, close to the ULX position, and weaker emission in the eastern part of the bubble and around the hotspot. 
In order to better characterize the bubble morphology, we created two images with different Briggs robust parameters $r$ \citep{Briggs1995}: with $r = -0.3$ to improve the sensitivity to extended emission (in particular, the emission from the eastern side of the bubble), and with $r = -0.6$ to maximize spatial resolution. The flux densities reported in this work were derived from the image with $r = -0.3$. 

We estimated the physical parameters of the bubble with a Markov Chain Monte Carlo (MCMC) approach, with uniform priors. We report best-fitting results with a 68\% confidence interval (in square brackets).

\subsection{Bubble geometry}\label{sec:geometry}

\begin{figure}
    \centering
    \includegraphics[width=1.0\linewidth]{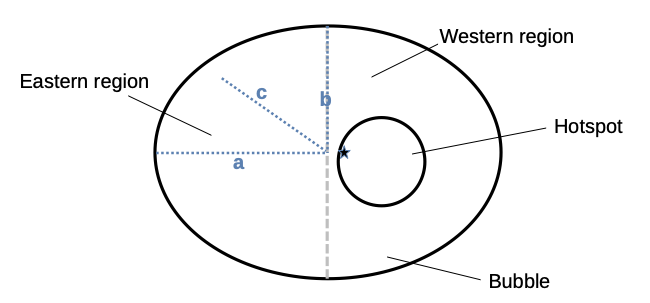}

    \caption{Schematic view of the bubble. The black ellipsoid represents the sky projection of the radio bubble. The star indicates the location of the ULX. The semi-major axes of the 3-D bubble are represented by dotted blue lines.}
    \label{fig:sketch}
\end{figure}

We modelled the radio bubble with an ellipsoid, centered at coordinates RA = 03$^h$ 18$^m$ 22$^s$.5, Dec = --66$^\circ$ 36$\arcmin$ 03$\arcsec$.5, with a major and minor axes of 27\arcsec$\times$20\arcsec, corresponding to $\sim$551$\times$408 pc at the distance of NGC 1313. 
This size was selected to include an area where the surface brightness exceeds 3$\sigma$, where $\sigma$ is the local averaged rms ($\sim$7 $\mu$Jy).

Thus, as shown in the sketch in figure \ref{fig:sketch}, we modelled the 3-D structure of the bubble as a prolate spheroid (football-like shape), with semi-axes a = 13.5\arcsec, b=c=10\arcsec.

The resulting volume of the bubble is 1.4$\times$10$^{63}$ cm$^{3}$. For the hotspot, we assumed a spherical shape, equal to the synthesized beam dimension, with $r=-0.3$, i.e. radius R = 3.4\arcsec = 69 pc = 2$\times$10$^{20}$ cm. The hotspot volume is thus $\leq$3.9$\times$10$^{61}$ cm$^{3}$. In order to avoid contamination from the bright hotspot, when studying the weaker emission in the rest of the bubble, we considered only the eastern region, i.e. half of the entire bubble. We assumed that the eastern region volume is half of the total bubble volume, i.e. 7$\times$10$^{62}$ cm$^{3}$. 

In order to compare the luminosity and electron densities in the hotspot and eastern regions, when studying the synchrotron emission (see section \ref{synchro}), we used a cylindrical unit-volume defined as follows: base equal to the beam area and length equal to the semi-minor axis of the spheroid, i.e. b. The volume of this cylindrical region is 9.1$\times$10$^{61}$ cm$^{3}$. We considered a filling factor, assumed to be $f$ = 0.1, to take into account the fact that the gas may not occupy the entire volume and to reduce the uncertainty in the volume estimate.

\subsection{Flux and in-band spectral index}
The average flux density from the whole bubble is 41$\pm$7 $\mu$Jy/beam.
The hotspot region is a circle centered on the brighter pixel (3\arcsec $\sim$63 pc from the ULX position), at coordinates RA = 03$^h$ 18$^m$ 21$^s$.8, Dec = --66$^\circ$ 36$\arcmin$ 04$\arcsec$.3, with radius 3\farcs4. The integrated flux in this region is 103$\pm$19 $\mu$Jy, and it was derived with the \textit{image fitting} tool in \textsc{carta} \citep{Comrie2019}, with FWHM = 6\farcs8$\times$6\farcs8 (equal to the beam width). 
The hotspot diameter is $\leq$139 pc at NGC 1313 distance.  In the eastern region, the average flux density is 36$\pm$7 $\mu$Jy/beam.
The in-band spectral index of a radio source can give information about the dominant emission process. We extracted the images in 4 different channels, as explained in section \ref{sec:ObsDataReduction}, with the aim of deriving the in-band spectral indices. 
We measured the flux density in each sub-band, and defined the specific flux densities $S_\nu$ at the central frequency of each sub-band. We then determined the best-fitting power-law spectral indices $\alpha$, defined such that $S_\nu \propto \nu^{\alpha}$.
We derived $S_{\nu}$ for the hotspot by fitting a Gaussian component in a circular region with the beam radius in the specific channel and deriving the corresponding integrated flux. For the total bubble and the eastern region, to take into account the fact that the beam dimension varies among the channels, we generated an image for each channel with the \textsc{casa} task \textit{imsmooth}\footnote{https://casadocs.readthedocs.io/en/stable/api/ tt/casatasks.analysis.imsmooth.html}, using the worst (larger) beam size, which was found in channel 0 (central frequency = 0.9629 GHz).  
We then measured the flux density for each channel and in each image.

\begin{figure}
    \centering
    \includegraphics[width=1.1\linewidth]{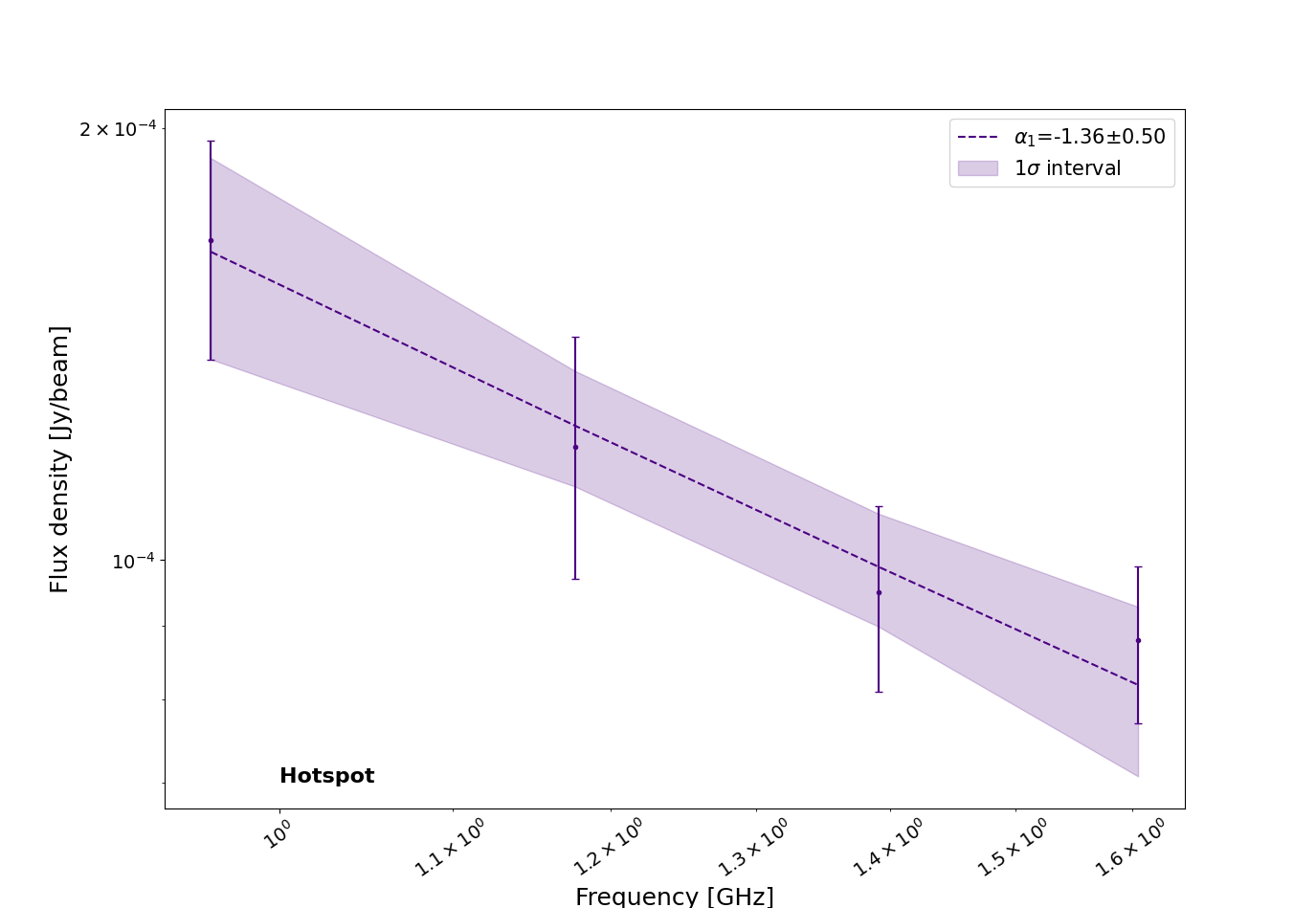}
    \includegraphics[width=1.1\linewidth]{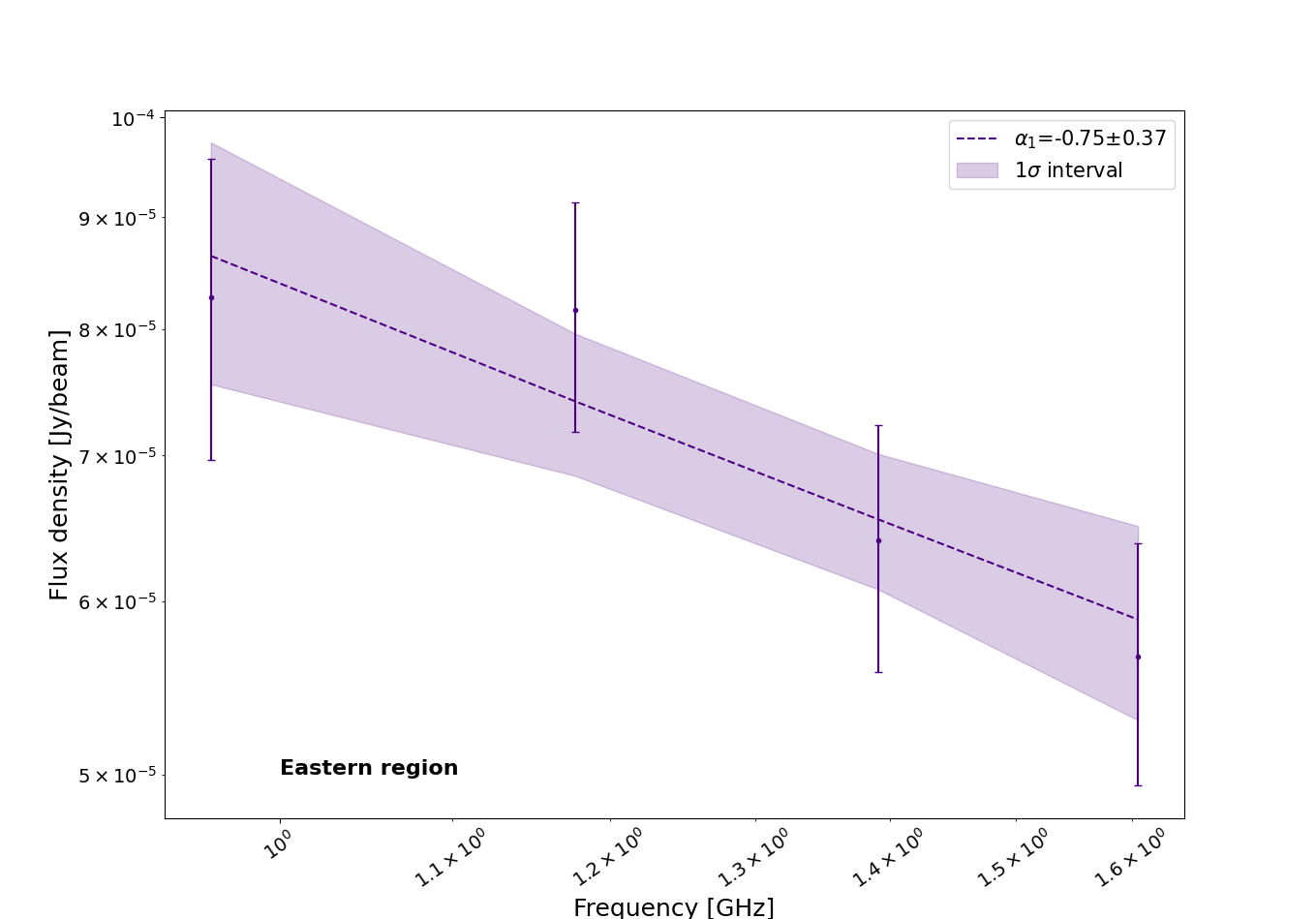}
    \caption{Top panel: in-band spectral index for the unresolved hotspot emission. Bottom panel: in-band spectral index for the extended emission in the eastern side of bubble.}
    \label{fig:spectralindex}
\end{figure}

We obtained a spectral slope $\alpha$ = --0.66$\pm$0.49 in the whole bubble, $\alpha$ = --1.55$\pm$0.57 for the hotspot region, and $\alpha$ = --0.74$\pm$0.54 in the eastern region (see figure \ref{fig:spectralindex}).
Both the entire bubble and the two selected regions have a steep spectrum with negative slope, suggesting optically thin synchrotron radiation. However, in all the analysed regions, also a flat shape is possible, within a 3$\sigma$ significance interval.
A flat radio spectrum can be explained with self-absorbed synchrotron radiation or thermal bremsstralhung emission. We will discuss these scenarios in the discussion section.
The flux densities for the whole bubble, from the total band and from each channel, are reported in table \ref{table:freq}.

\begin{table*}

\centering                          % used for centering table
    \begin{tabularx}{1\textwidth} { 
    >{\centering\arraybackslash}X  
    >{\centering\arraybackslash}X  
    >{\centering\arraybackslash}X }
%\begin{tabular}{c c c}     
    \hline      
%                       % To combine 2 columns into a single one
    \rowcolor{gray!20}
     & Source related parameters & \\ 
    \hline                    

    & Distance (d) & 4.25 Mpc \citep{Tully2013}\\ 
    & Bubble semi-axes & a=13.5$\arcsec\sim$275 pc; b=c=10$\arcsec\sim$204 pc\\
    Measured & Bubble volume (ellipsoid) & 1.4$\times$10$^{63}$ cm$^{3}$\\
     & Cylinder base radius & 3.4$\arcsec\sim$60 pc\\
    & Cylinder length & 10$\arcsec\sim$204 pc\\
    & Unit volume (cylinder) & 9.1$\times$10$^{61}$ cm$^{3}$\\

    \hline
    \rowcolor{gray!20}
    & Total bubble -- thermal  & \\
    \hline
    Measured & Integrated flux density  & 41$\pm$7 $\mu$Jy/beam\\
    & Temperature (assumed) & 10$^{4}$ -- 3$\times$10$^{6}$ K\\ 
    \hdashline
    & Electron density (pre-shock) & 2.2 [1.7 -- 2.6] cm$^{-3}$ \\
    & Electron density (post-shock) & 9.0 [6.9 -- 10.4] cm$^{-3}$\\
    Inferred & ISM gas density & 5.1 [3.9 -- 6.0]$\times$10$^{-24}$ gr cm$^{-3}$\\
    & Gas density (post-shock) & 2.1[1.6 -- 2.4]$\times$10$^{-23}$ gr cm$^{-3}$\\
    & Shock front velocity & (0.2 -- 3.6)$\times$10$^{7}$ cm s$^{-1}$\\
    \hline
    \rowcolor{gray!20}
    & Eastern region -- non-thermal & \\
    \hline
    Measured & Flux density &  36$\pm$7 $\mu$Jy/beam\\
    & Integrated Luminosity &  2.9 [1.0 -- 32]$\times$10$^{35}$ erg s$^{-1}$\\
    \hdashline 
    & Pressure (minimum energy) & 9.1 [2.0 -- 76]$\times$10$^{-12}$ erg cm$^{-3}$\\
    Inferred  & Magnetic field (minimum energy)& 1.7 [0.9 -- 4.9]$\times$10$^{-5}$ Gauss\\
    (equipartition) & Synchrotron electron density & 1.9 [0.1 -- 44]$\times$10$^{-8}$ cm$^{-3}$ \\

    \hline
    \rowcolor{gray!20}
    & Hotspot -- non-thermal  & \\
    \hline
    Measured & Flux density & 103$\pm$19 $\mu$Jy\\
    &  Integrated Luminosity & 5.8 [0.2 -- 470]$\times$10$^{37}$ erg s$^{-1}$ \\
    \hdashline
    & Pressure (minimum energy) & 4.8 [0.4 -- 69]$\times$10$^{-10}$ erg cm$^{-3}$ \\
    Inferred  & Magnetic field (minimum energy)& 1.2 [0.4 -- 4.7]$\times$10$^{-4}$  Gauss\\
    (equipartition) & Synchrotron electron density & 4.9 [0.2 -- 150]$\times$10$^{-6}$ cm$^{-3}$ \\
 
    \hline
    \rowcolor{gray!20}
    & Bubble model energetics  & \\

    \hline
    Inferred (bremsstrahlung) & Mechanical power & 2.6 [0.6 -- 45]$\times$10$^{39}$ erg s$^{-1}$\\
    &  Bubble energy & 3.2 [2 -- 21]$\times$10$^{53}$ erg \\
    \hline
    Inferred (optical) & Mechanical power & 5.2 [3.3 -- 9.0]$\times$10$^{39}$ erg s$^{-1}$ \\
    & Bubble energy & 3.2 [2 -- 5.5]$\times$10$^{53}$ erg \\
    \hline
    \rowcolor{gray!20}
    & Jet model energetics ($\theta$ = 1 -- 30 deg) & \\
    \hline
    Inferred (bremsstrahlung) &  Mechanical power & 3.3 [0.1 -- 29]$\times$10$^{38}$ erg s$^{-1}$\\
    & Lobe pressure & 9.8 [0.8 -- 55]$\times$10$^{-12}$ erg cm$^{-3}$\\
    \hline
    Inferred (optical) &  Mechanical power & 1.1 [0.1 -- 3.7]$\times$10$^{37}$ erg s$^{-1}$\\
    & Lobe pressure & 7.4 [1 -- 21]$\times$10$^{-13}$ erg cm$^{-3}$\\
    \hline\hline
    Inferred (bremsstrahlung) & Jet/bubble age & 4.2 [1.6 -- 6.5] Myr \\
    Inferred (optical) & Jet/bubble age & 2 [1.6 -- 2.7] Myr \\
    \hline
    \end{tabularx}                 

\caption{Measured and inferred parameters for the bubble around NGC 1313 X-2. For each inferred quantity, we give the median value and, in square brackets, the 68\% interval derived with the MCMC approach.}
\label{table:param}      % is used to refer this table in the text
\end{table*}

\subsection{Optically thin synchrotron}\label{synchro}
Given that both the hotspot and the eastern region show a steep spectral slope, we modelled their emission with optically thin synchrotron radiation. We considered a cylindrical unit volume (base equal to the beam area and length = b), see section \ref{sec:geometry} for more details, to allow a comparison between the two emitting regions.

The integrated radio luminosity is calculated by integrating the flux density ($F_{\nu}$) over a range of frequencies. 
\begin{equation}
    L = 4\pi D^{2} \int_{\nu_{1}}^{\nu_{2}} F_{\nu} d\nu = 4\pi D^{2} F_{\nu_{2}} \nu_{2}^{-\alpha} \left(\dfrac{\nu_{2}^{\alpha + 1} - \nu_{1}^{\alpha + 1}}{\alpha + 1} \right),
\end{equation}
where $D$ is the galaxy distance in cm and $\alpha$ is the spectral slope. For the integration limits, we used a typical frequency range for synchrotron emission, which is $\nu_{1}$ -- $\nu_{2}$ = 10$^{7}$ -- 10$^{11}$ Hz (see e.g. \citealt{Kaiser2004}). 
The magnetic field at equipartition is given by (e.g. \citealt{Longair1994}):
\begin{equation}
    B_{eq} = \left( 6\pi \frac{\eta}{f} c_{12} \frac{L}{V} \right) ^{\frac{2}{7}},
\end{equation}
%where $c_{12} = c_2^{-1}c_1^{1/2}\tilde{c}(p,\nu_1,\nu_2)$, $p$ = 1-2$\alpha$, $c_1$ = 6.27$\times$10$^{18}$
where $c_{12}$ is a pseudo-constant which includes information about the slope of the spectrum in the given frequency range (see the appendix in \citealt{Motta2025} for a detailed definition), $p$ = 1--2$\alpha$, $c_1$ = 6.27$\times$10$^{18}$ and $c_2$ = 2.37$\times$10$^{-3}$ in cgs units \citep{Pacholczyk1973}, $f$ is the filling factor and $\eta$ is the energy of the protons accompanying the electrons. In our calculation we assumed $f$ = 0.1 and $\eta$ = 1.
The pressure at equipartition can be derived with the equation:
\begin{equation}
    P = \frac{7}{9} \frac{B_{eq}^{2}}{8\pi} (k+1)
\end{equation}
with $k$, which we assumed equal to 0.01\footnote{Using $k\sim$0 means that the synchrotron emission is dominated by leptons, as it is usually assumed for X-ray binaries (see e.g. \citealt{Fender2006}).}, the ratio between the internal energy of the particles that do not contribute to synchrotron emission and the sum of the energy in the magnetic field and in the relativistic electrons. 
We also derived the electron density that contributes to the synchrotron emission, assuming the cylindrical unit volume described above:
\begin{equation}
    n_{e,syn} = \dfrac{(3 - p)}{(1 - p)} \frac{c_{1} L}{c_{2} BV} \dfrac{[\nu_{2}^{(1-p)/2} - \nu_{1}^{(1-p)/2}]}{[\nu_{2}^{(3-p)/2} - \nu_{1}^{(3-p)/2}]}.
\end{equation}

For the eastern region, we obtained an integrated luminosity $L$ = 2.9 [1.0 -- 32]$\times$10$^{35}$ erg s$^{-1}$. The magnetic field at equipartition in this region is $B$ = 1.7 [0.9 -- 4.9]$\times$10$^{-5}$ G, and the pressure is $P$ = 9.1 [2 --  76]$\times$10$^{-12}$ erg cm$^{-3}$. The electron density contributing to synchrotron emission is $n_{e,syn}$ = 1.9 [0.1 -- 44]$\times$10$^{-8}$ cm$^{-3}$.

In the hotspot, we obtained a luminosity $L$ = 5.8 [0.2 -- 470]$\times$10$^{37}$ erg s$^{-1}$, a magnetic field at equipartition $B$ = 1.2 [0.4 -- 4.7]$\times$10$^{-4}$ G, a pressure $P$ = 4.8 [0.4 -- 69]$\times$10$^{-10}$ erg cm$^{-3}$ and an electron density $n_{e,syn}$ = 4.9 [0.2 -- 150]$\times$10$^{-6}$ cm$^{-3}$.

\subsection{Thermal bremsstrahlung} \label{sec:brems}
Even if less probable than a steep spectrum, a flat spectral shape cannot be excluded for the bubble around NGC 1313 X-2, within 3$\sigma$. Thus, for completeness, we also treat the case of a thermal bremsstrahlung emission. Should bremsstrahlung be the dominant emission process, we can derive the density of the interstellar medium $n_{ISM}$, from the temperature of the bubble.
In order to have efficient bremsstrahlung emission, we need a fully ionised and consequently low density gas, which means that we need a temperature in the interval 10$^{4}$ K (which allows hydrogen to be completely ionised and to produce bremsstrahlung radiation) and 3$\times$10$^{6}$ K (above which cooling becomes significant), see e.g. \citealt{Gould1980}. 
For bremsstrhalung emission, the temperature can be derived as $T = \dfrac{3 v_{sh}^{2} m_{h}}{16 k_{b}}$, with $m_{h}$ the hydrogen mass and $k_{b}$ the Boltzmann constant in cgs units. Inverting the above formula, we obtained a shock velocity ($v_{sh}$) in the interval  2.1$\times$10$^{6}$ -- 3.6$\times$10$^{7}$ cm s$^{-1}$.
From the temperature, and assuming a fully ionised gas, we can derive the electron number density, with the equation:
\begin{equation}\label{eq:density}
    n_{e,brem} (T) = \sqrt{\dfrac{L_{\nu}}{V g(\nu,T) \sqrt{T} C_{radio} exp\left ( \frac{h\nu}{k_{b}T}\right)}}
\end{equation}
where $g(\nu,T)$ is the Gaunt factor and $C_{radio}$ = 6.8$\times$10$^{-38}$ erg s$^{-1}$ cm$^{-3}$ Hz$^{-1}$. In the case of strong shocks, and assuming a monoatomic gas, the pre-shock density is four times smaller than the shocked material, as derived from the Rankine-Hugoniot condition \citep{Landau1991}. The post-shock density, in units of gr cm$^{-3}$, can be derived from the number density $n_{post}$ = 1.370 $m_{h}$$n_{e,Brem} (T) $, because we assumed fully ionised hydrogen, meaning that the electron number density corresponds also to the proton number density. 

We give results for the whole bubble, in order to have an average $n_{ISM}$ to be used as input when applying physical models (see section \ref{sec:modelling}). We obtained an average electron number density (post-shock) = 9.0 [6.9 -- 10.4] cm$^{-3}$ and a post-shock density 2.1 [1.6 -- 2.4]$\times$10$^{-23}$ gr cm$^{-3}$. The pre-shock values are: 2.2 [1.7 -- 2.6] cm$^{-3}$ and 5.1 [3.9 -- 6.0]$\times$10$^{-24}$ gr cm$^{-3}$.

\section{Modelling}\label{sec:modelling}
 \subsection{Assumptions and procedure to estimate energy transfer}
In order to estimate both  the mechanical power needed to form the bubble and its age, the standard bubble model from \cite{Weaver1977} (see also \citealt{Castor1975}) is usually applied to ULXs. Originally developed for wind-blown bubbles around massive stars, the model describes a spherically symmetric bubble inflated by a continuous input of mechanical energy (a wind or jet), that expands into a uniform ambient
medium. We will proceed as follows: first, we apply the standard model, then, considering that the elongated shape of the bubble around NGC 1313 X-2 may suggest that the bubble is inflated by a rather collimated outflow - a jet - rather than by a wind with a larger opening angle, we also apply the model from \cite{Kaiser1997}. This model was first derived for extragalactic FR II\footnote{Fanaroff-Riley Class II (FR II): powerful extragalactic radio galaxies with edge-brightened radio lobes \citep{Fanaroff1974}} jets and later on adapted for and applied to X-ray binaries (\citealt{Kaiser2004}). While the Weaver bubble model is agnostic of the nature of the mechanical energy source, the Kaiser jet model assumes a geometry for the outflow, and takes into account the opening angle of the outflow. When we applied the jet model, we considered a range of opening angles, 
to account for both the fact that we do not know the opening angle of the outflow and that in ULXs we expect the outflow's opening angle to vary with time.

\subsection{Mechanical power - standard bubble theory}

Following the standard bubble theory, we assume that a shock was formed by the interaction of an outflow with the ISM. This model assumes a constant injection of mechanical power in a uniform ISM. The resulting mechanical power is an estimate of the mechanical power averaged in time injected into the bubble. According to this model, the bubble is composed of four regions: 1) a free expansion region, where the unshocked outflow from the central source expands; 2) shocked outflow: the hot outflow passing through the reverse (inner) shock; 3) shell of shocked ISM: ambient material, swept up and compressed by the forward (outer) shock, that produces the optical emission lines, due to radiative cooling; 4) the unperturbed ISM.
Assuming that the bubble is in an energy-driven phase, when the reverse shock is still adiabatic because radiative losses from the hot region 2) are negligible, the relation between the bubble size ($R$) and the time ($t$) is the following:
\begin{equation}
    R(t) = \alpha_{a} \left( \dfrac{L_{w}t^{3}}{n_{ISM}m_{p}}\right)^{\frac{1}{5}}
\end{equation}
where $\alpha_{a}$ = 0.76 is a dimensionless constant of order unity (the exact value comes from the detailed solution in \citealt{Weaver1977}), $n_{ISM}$ is the unshocked interstellar medium density and $m_{p}$ is the hydrogen mass. Solving for $L_{w}$, we can obtain the mechanical power injected in the bubble. If bremsstrahlung is the dominant radiation process in the bubble, we can use the ISM density derived in section \ref{sec:brems}. We found  $L_{w}$ = 2.6 [0.6 -- 45]$\times$10$^{39}$ erg s$^{-1}$ and $E_{bubble}$ = 3.2 [2.0 -- 21]$\times$10$^{53}$ erg. 
In case of dominant synchrotron radiation, we cannot estimate $n_{ISM}$ from the radio emission, thus we used, instead, input values from optical studies, i.e. shock velocity of 80 km s$^{-1}$ and $n_{ISM}$ = 0.45 cm$^{-3}$ from optical lines \citep{Zhou2022}. Deriving the corresponding $t$ (see section \ref{age}), $L_{w}$ = 5.2 [3.3 -- 9.0]$\times$10$^{39}$ erg s$^{-1}$ and the total energy content of the bubble is $E_{bubble}$ = 3.2 [2.0 -- 5.5]$\times$10$^{53}$ erg.

\subsection{Jet power - Jet case} 
Motivated by the elongated morphology, we consider the case of a jet-driven bubble. In addition, \citealt{Huang2026}, comparing the results of their hydrodynamical simulations with observations, estimated an outflow's opening angle $\leq$ 25 deg for NGC 1313 X-2. We notice that projection effects (depending on the viewing angle) or/and a non-uniform ISM may also influence the bubble geometry. In the case of a jet-inflated bubble, we can apply the model from \cite{Kaiser1997}, adapted for X-ray binaries (\cite{Kaiser2004}, see also \citealt{Gallo2005,Atri2025,Motta2025,Mariani2025}). According to this model, supersonic jets launched from the X-ray binary system interact with the surrounding ISM, producing strong shocks. The jets are responsible of energy transfer from the central source to the surrounding environment, with the consequent formation of extended radio lobes.
In the model by \cite{Kaiser1997}, the length scale is given by 
\begin{equation}
    L_0 = \left( \frac{Q_0^2} {n_{ISM}^2 c^6 (\gamma_j-1) }\right)^{1/4},
\end{equation}
where $c$ the speed of light, $\gamma_{j}$ the Lorentz factor and $Q_0$ the jet power. Under the assumption of a constant energy transport rate ($Q_0$), for each side of the jet, and a constant ISM density, the large-scale structure created by the jet evolves in a self-similar way, beyond the jet characteristic length scale $L_0$. If $L_0$ is smaller than the jet length, the assumed model is valid. Assuming an outflow velocity of $\sim$0.1c,  
we obtained a Lorentz factor $\gamma_j\sim$1.1, which also maximizes the $L_0$ estimate.
For reasonable values of $Q_0$ in ULXs, i.e. 10$^{39}$ erg s$^{-1}$, $L_0$ resulted $\sim$10$^{-3}$ pc, while the jet length ($L_{jet}$), which we assumed equal to the semi-major axis dimension, is 2.6$\times$10$^{2}$ pc, orders of magnitude larger than $L_0$; thus, we can apply the jet model. 

The jet power $Q_0$ is given by the following equation:

\begin{equation}
 Q_0 = \left( \frac{5}{3}\right)^{3} \frac{n_{ISM}}{C_{1}^5} L_{jet}^{2} v^{3},  
\end{equation}
the constant $C_1$ depends on the gas thermodynamical properties and on the aspect ratio ($R_{ax}$) of the inflated lobe, which includes also the dependence from the jet opening angle, see e.g. \cite{Motta2025} for a detailed definition, $n_{ISM}$ is the density of the unshocked ISM and $v$ is the jet velocity. 

The self-similar model from \cite{Kaiser2004} allows us to estimate the lobe pressure associated to the jet activity. This pressure can be derived as:

\begin{equation}
    P_{lobe} = 0.0675  \frac{C_{1}^{10/3}}{R_{ax}^2}  \left( \frac{n_{ISM} 
    Q_0^2}{L_{jet}^4} \right)^{1/3}.
\end{equation}

For opening angle in the range 1--30 deg, and using the ISM density and the velocity range obtained assuming bremsstrahlung, we obtained $Q_0$ = 3.3 [0.1 --  29]$\times$10$^{38}$ erg s$^{-1}$
and $P_{lobe}$ = 9.8 [0.8 -- 55]$\times$10$^{-12}$ erg cm$^{-3}$.
The values obtained using input $n_{ISM}$ and $v$ from the optical \citep{Zhou2022} are instead $Q_0$ = 1.1 [0.1 --  3.7]$\times$10$^{37}$ erg s$^{-1}$
and $P_{lobe}$ = 7.4 [1.0 -- 21]$\times$10$^{-13}$ erg cm$^{-3}$.

\subsection{Jet/Bubble age}
\label{age}
The jet or bubble age can be derived using the following relation (see e.g. \citealt{Weaver1977,Kaiser2004}):
\begin{equation}
    t = \dfrac{3R}{5v_{sh}}
\end{equation} 
with $R$ the shock distance from the central source, i.e. the semi-major axis of the bubble in our case and $v_{sh}$ the shock/jet velocity. Using the velocity range allowed by the bremsstrahlung assumption, % with uniform prior, and running an MCMC simulation, 
we obtained an age of 4.2 [1.6 -- 6.5] Myr. Using, instead, $v_{sh}$ = 80 km s$^{-1}$ from optical lines (see e.g. \citealt{Zhou2022}), we obtained $t$ = 2.0 [1.6 -- 2.7] Myr. We note that the optical and radio shocks may not trace the same expanding gas, as found, for example, in the case of the bow shock of Cyg X-1 \citep{Atri2025}. In that case,  different velocities and ages are expected using radio and optical parameters.

%--------------------------------------------------------------------

\section{Discussion}\label{sec:Discussion}
We have analysed the radio emitting bubble around the pulsating ULX NGC 1313 X-2, which was already known in the optical band (see e.g. \citealt{Pakull2002,Pakull2003,Zampieri2004,Ramsey2006,Zhou2022}), but it was never detected in the radio band before this work. 
This is the first radio detection of a bubble around a PULX. It shows extended emission and compact emission from a bright hotspot. 
We obtained this radio detection thanks to the superior surface brightness sensitivity of MeerKAT, which is particularly suitable to observe faint extended structures. Most of the previous searches for radio emission around ULXs have been done with radio telescopes, such as ATCA and the Very Large Array (VLA), with a more limited surface brightness sensitivity (see e.g. \citealt{Panurach2024} who found  nor jet or bubble-like radio emission around any extragalactic PULX). 

\subsection{Our assumptions}
We considered the area including emission detected at least 3$\sigma$ above the average rms level in the MeerKAT image, modelling it with an ellipsoidal shape. 
In our analysis, we focused on two regions identified in the radio image: a bright hotspot in the western side of the bubble, and the eastern half of the bubble dominated by weaker and diffuse emission. We derived the in-band spectral index and assumed it reflected optically thin synchrotron emission whenever the powerlaw index was negative.  
Flat spectral slopes can instead be explained with a self-absorbed synchrotron (compact jet case) or thermal bremsstrahlung emission. In order to quantify the mechanical power injected in the bubble, we applied two different models: the standard bubble model from \cite{Weaver1977} usually applied to ULXs, and the self-similar jet model from \cite{Kaiser1997}.

\subsection{Comparison with H$_{\alpha}$ emission}
\begin{figure*}
    \centering
    \includegraphics[width=0.9\linewidth]{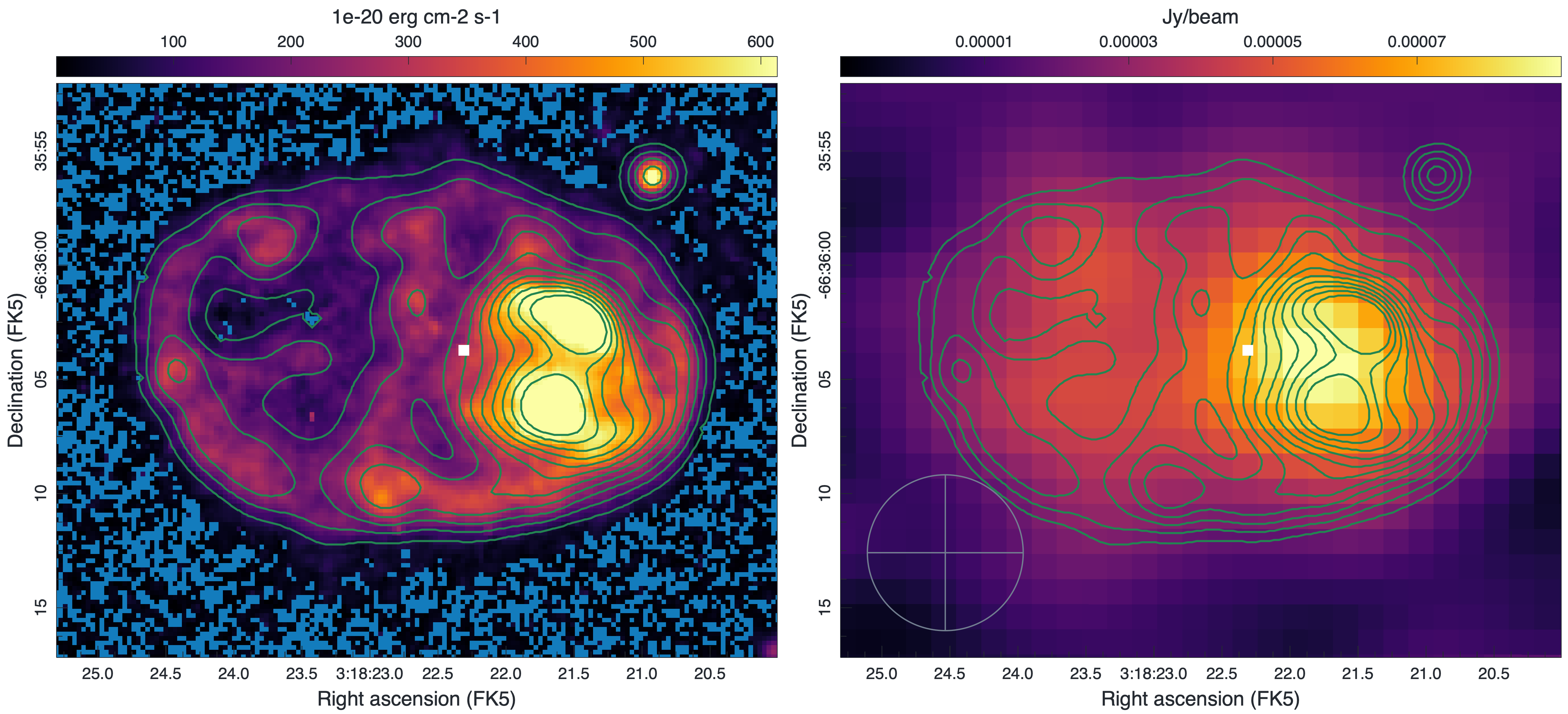}
    \caption{Left: MUSE H$_{\alpha}$ image of NGC 1313 X-2 bubble. Right: MeerKAT L-band image of the radio bubble around the ULX NGC 1313 X-2, with superimposed the optical contour from MUSE data. The white point is the Chandra position of the ULX NGC 1313 X-2.}
    \label{fig:MUSE-MeerKAT}
\end{figure*}

We compare our MeerKAT image with the H$_{\alpha}$ map from \cite{Gurpide2024}, see figure \ref{fig:MUSE-MeerKAT} (see also \citealt{Zhou2022}). The bubble dimension is similar in the two energy bands. We note also some similarities in the bubble morphology between the H$_{\alpha}$ and radio emission: in both the MUSE and MeerKAT data we observe an enhanced emission in the western part of the bubble, close to, but not centered on, the ULX position, whereas a fainter diffuse emission is visible in the eastern half of the bubble and around the hotspot. 
Our spectral analysis suggests dominant synchrotron optically thin emission (steep spectrum), both in the hotspot and in the eastern region. On the other hand, we cannot exclude a contribution from thermal emission, given that the spectrum is consistent with a flat shape at 3$\sigma$.

The dimension of the hotspot with enhanced radio emission is consistent with the beam dimension, and thus with point-like emission. 
A possible explanation, in case of a flat spectrum, is that we are observing a non-resolved compact radio jet, responsible for the formation of the extended bubble. However, given the offset of the hotspot center from the ULX position and the fact that a steep spectrum is more probable, a more plausible explanation is that the hotspot emission comes from the interaction of an extended jet with the ISM or a pre-existing ULX bubble, causing enhanced synchrotron emission. Indeed, we expect enhanced pressure and magnetic field strength with a consequent acceleration of the electrons in the region where the outflows interacts with the ISM, producing a brighter radio spot.

The larger extent of the bubble, with respect to Galactic X-ray binaries, can be explained with the larger age (10$^{5-6}$ yr) of ULX bubbles, and the higher energy input. While in the radio image we observe a single bright spot, in the H$_{\alpha}$ map there are two different bright spots. This difference may be due to the better angular resolution of MUSE, but we cannot exclude that we are seeing different emission components in the two bands. 

The bubble around NGC 1313 X-2 may have formed by the shock produced by the interaction of an outflowing wind or jet with the dense ISM. 
Evidence of winds, detected via absorption features, has been reported in the catalog from Kosec et al. (\citealt{KosecCatalog,Kosec2021}). Moreover, there is a recent claim of an ultrafast outflow with a velocity of $\sim$0.2c in NGC 1313 X-2, obtained from the stacking of multiple XMM-Newton observations, including new, deeper RGS data (Caserta et al. in preparation).

Considering the wind model, we obtained a kinetic output for NGC 1313 X-2 comparable to, or higher than, the radiative power of its accretion disc \citep{Robba2021}. The values obtained for the bubble mechanical power and energy, $\sim$10$^{39-40}$ erg s$^{-1}$ and $\sim$10$^{53-54}$ erg, are consistent with those usually observed in other ULX bubbles (e.g. \citealt{cseh2012,Gurpide2022,Guo2023}). This finding suggests that both BHs and NSs may produce similar effects on the surrounding environment. Regardless, we have to remember that the compact object nature in ULXs is confirmed only in the small population of known PULXs, while the other ULXs may contain either a BH or a NS.

\subsection{Comparison with other sources}
\begin{figure*}
    \centering
    \includegraphics[width=0.9\linewidth]{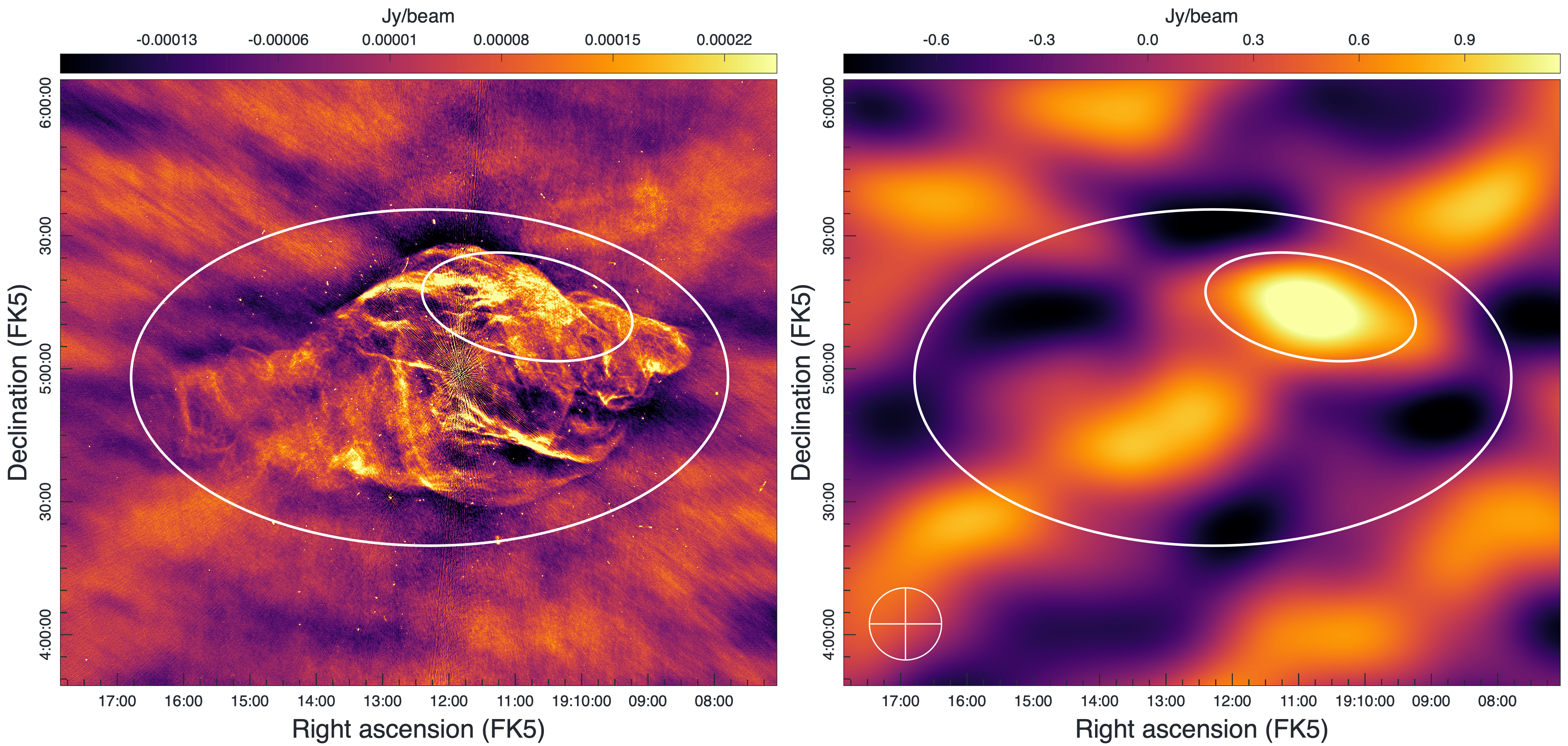}

    \caption{Left: MeerKAT L-band image of SS433. Right: image of SS433, assuming the same beam/bubble size proportion of NGC 1313 X-2 (i.e. as if SS433 was at the same distance as X-2). }
    
    \label{fig:SS433}
\end{figure*}

\textbf{SS433}: SS433 is thought to be a ULX with high inclination with respect to the line of sight, which prevents us to observe this source with X-ray luminosity typical of ULXs, i.e. above 10$^{39}$ erg s$^{-1}$, (e.g. \citealt{Middleton2021}). Both outflowing winds and jets have been observed around SS433 (see e.g. \citealt{Begelman1980,Marshall2002,Begelman2006,Marshall2013}). Starting from the MeerKAT image of W50, the nebula around SS433, we reprocessed the image, assuming a larger beam, to obtain the same proportion between the bubble and the beam size that we have in the image of NGC 1313. 
We found that -- if observed with resolution similar to that of MeerKAT compared with the size of the bubble around NGC 1313 X-2 --  W50 would appear rather weak, and characterized by a brighter region (highlighted with the smaller white ellipse in figure \ref{fig:SS433}). Comparing the original MeerKAT image with the reprocessed one, we observe that the bright region in the latter is associated with bright filaments in the nebula. Hence, while we cannot assume that the bubble in NGC 1313 has the same characteristics of W50, we cannot exclude that the hotspot in the bubble is not in fact associated with the ULX, but instead is related with the nebula itself.

\textbf{NGC7793 S26}: Another system that is interesting to compare with our target is the microquasar S26 in NGC 7793 \citep{Pakull2010}. 
This source is surrounded by an extended structure detected in both radio and optical, with dimension $\sim$300$\times$150 pc, characterised by a core visible in optical and X-rays, and two bright hotspots in X-rays and radio at either side of the core. The structure surrounding S26 is in many ways similar to the large scale jet-induced structure observed in radio around the microquasar GRS 1758-258 (\citealt{Marti2017, Mariani2025}).

The apparent core luminosity L$_{x}$ of S26 is $\sim$7$\times$10$^{36}$ erg s$^{-1}$, i.e. orders of magnitude smaller than in ULXs. The maximum inferred shock expansion velocity is $\sim$250 km s$^{-1}$, and the mechanical power derived with the \cite{Weaver1977} standard bubble model is $\sim$10$^{40}$ erg s$^{-1}$.
This mechanical power is consistent with the interval we derived for NGC 1313 X-2 bubble, applying the standard bubble model.

%--------------------------------------------------------------------

\section{Conclusions}\label{sec:Conclusioni}
In this work, we have presented the analysis of the first radio bubble detected around an extragalactic PULX, thanks to the high surface brightness sensitivity of MeerKAT. 
From our analysis we found that the bubble emission is most likely dominated by optically thin synchrotron emission. The elongated shape of the bubble suggests a rather collimated outflow. The bright hotspot region, centered at $\sim$63 pc from the ULX position, can be interpreted as the interaction site between the outflows and the ISM, rather than a non-resolved compact jet. Future, higher spatial resolution observations may allow us to better probe the hotspot's structure, and assess its similarity to the bright filaments observed around SS433.

Quantifying the ULX output strongly depends on models and assumptions: we found a mechanical power of $\sim$10$^{37-38}$ erg s$^{-1}$ for a collimated jet, and of $\sim$10$^{39}$ erg s$^{-1}$ in case of a large opening angle wind. The ULX's output, transferred to the ISM through the outflows, in the form of kinetic energy, is  comparable, or even larger, than their extremely high radiative output, similar to what is observed in a few Galactic X-ray binaries. %   

Only a few ULX radio bubbles have been studied in detail. MeerKAT is a suitable instrument to discover and study new ULX bubbles in the radio: further studies of this source, and of other similar objects, will be important to understand the ULXs impact on their environment.

%--------------------------------------------------------------------

\begin{acknowledgements}
      
The MeerKAT telescope is operated by the South African Radio Astronomy Observatory, which is a facility of the National Research Foundation, an agency of the Department of Science, Technology and Innovation. We acknowledge the use of the ilifu cloud computing facility – www.ilifu.ac.za, a partnership between the University of Cape Town, the University of the Western Cape, Stellenbosch University, Sol Plaatje University and the Cape Peninsula University of Technology. The ilifu facility is supported by contributions from the Inter-University Institute for Data Intensive Astronomy (IDIA – a partnership between the University of Cape Town, the University of Pretoria and the University of the Western Cape), the Computational Biology division at UCT and the Data Intensive Research Initiative of South Africa (DIRISA). This work made use of the CARTA (Cube Analysis and Rendering Tool for Astronomy) software (DOI 10.5281/zenodo.3377984 - https://cartavis.github.io).  CS and EA acknowledge funding from the Italian Space Agency, contract ASI/INAF n. I/004/11/4. CS, AB, AW, CP, EA, RA, MI acknowledge financial support from the Bando Ricerca Fondamentale INAF 2024 Large Grant "Timing the Ultra Luminous X-ray Pulsars (TULiP)". PA is supported by the WISE fellowship program, which is financed by NWO. MI is supported by the ERC Proof of Concept "DeepSpacePulse" (No. 101189496) and acknowledges funding from the Catalan grant SGR2021-01269 (PI: Graber/Rea), the Spanish grant ID2023-153099NA-I00 (PI: Coti Zelati), and by the program Unidad de Excelencia Maria de Maeztu CEX2020-001058-M, financed by MCIN/AEI/10.13039/501100011033, and by the MaX-CSIC Excellence Award MaX4-SOMMA-ICE.

\end{acknowledgements}

\bibliographystyle{aa} % style aa.bst
\bibliography{mybiblio}{}

\end{document}